\documentclass[runningheads]{llncs}

\usepackage[T1]{fontenc}
\usepackage[utf8]{inputenc}
\usepackage{graphicx}
\usepackage{url}
\usepackage{amsmath}
\usepackage{float}
\usepackage{caption}
\usepackage{hyperref}
\hypersetup{
    colorlinks=true,
    linkcolor=blue,
    citecolor=blue,
    urlcolor=blue
}
\usepackage{array}
\usepackage{tabularx}
\usepackage{booktabs}
\usepackage{ragged2e}
\usepackage{makecell}
\usepackage{adjustbox}
\usepackage{subcaption}
\usepackage{placeins}

\begin{document}

\title{Pattern Discovery in Urban Fire Incidents Using Multi-Year Emergency Response Records}
\titlerunning{Urban Fire Dynamics in Izmir}

\author{
Emiray Durmaz\inst{1}$^{*,\dagger}$ \and
Özcan Burak Şanlılar\inst{1}$^{*}$ \and
Selen Öznur\inst{1}$^{*}$ \and
Denizhan İzdal\inst{2}$^{*}$ \and
Alper Demir\inst{1}$^{*}$
}

\authorrunning{Durmaz, Şanlılar, Öznur, İzdal, Demir}

\institute{
Department of Computer Engineering, Izmir University of Economics, Izmir, Turkey
\and
Department of Electrical and Electronics Engineering, Izmir University of Economics, Izmir, Turkey\\
\email{\{emiray.durmaz, burak.sanlilar, selen.oznur, denizhan.izdal\}@std.izmirekonomi.edu.tr, alper.demir@ieu.edu.tr}
}

\maketitle

\begingroup
\renewcommand{\thefootnote}{}
\footnotetext{* These authors contributed equally to this work.}
\footnotetext{$\dagger$ Corresponding author: emiray.durmaz@std.izmirekonomi.edu.tr}
\footnotetext{This is a preprint version of the paper published in the Proceedings of the 3rd International Conference on Emerging Trends and Applications in Artificial Intelligence (ICETAI 2026).}
\endgroup

\begin{abstract}
This study analyzes urban fire incident patterns in Izmir between 2022 and 2025 using an official dataset provided by the Izmir Metropolitan Municipality Fire Department. It examines how fire incidents vary across time, districts, and operational conditions, and explores the factors related to response performance and incident severity. Using exploratory data analysis, regression modeling, and district-level clustering, the study reveals clear temporal, spatial, and operational patterns in the fire records. The findings show strong seasonal concentration in late spring and summer, substantial district-level variation in response times, and notable differences in fire causes between urban and rural areas. In addition, district clustering highlights distinct operational profiles across the city and suggests important spatial differences in risk and response conditions. These results provide a data-driven basis for improving emergency planning, resource allocation, and risk-aware urban fire management.
\end{abstract}

\section{Introduction}

Urban fire safety is important for protecting human life, property, and the general functioning of a city. Fire incidents can cause serious damage and create difficulties for emergency response systems. In growing metropolitan areas such as Izmir, understanding fire patterns is necessary for improving response performance, planning resources more effectively, and supporting safer and more resilient urban management.

In this paper, we analyze fire incident data collected by the Izmir Metropolitan Municipality Fire Department between 2022 and 2025~\cite{izmirdata}. Our motivation comes from the importance of fire safety as a major part of urban risk management, especially in a large and developing city like Izmir. Because Izmir includes dense urban districts as well as expanding peri-urban and rural areas, fire risk can vary across space and time. In addition, seasonal conditions such as hot and dry periods may also affect fire activity.

The main goal of this study is to investigate the temporal, operational, and spatial patterns of fire incidents in Izmir. By analyzing this dataset, we aim to identify common fire causes, response time patterns, resource usage behavior, and possible relationships with casualty outcomes. These patterns may provide useful insights for emergency management authorities, urban planners, and local decision-makers seeking to improve fire response strategies and support risk-aware urban planning.

\section{Data-Driven Approaches in Urban Fire Studies}

Recent studies on fire analysis have used different data-driven methods to understand fire behavior and support planning decisions. One important group of studies focuses on response time and operational performance. KC and Corcoran showed that fire response times can vary across different parts of a city, which means that location plays an important role in emergency service performance~\cite{kccorcoran2017}. Similarly, Urfal{\i} and Eymen used GIS and machine learning methods to estimate fire response times and support route planning in T\"urkiye, showing that data-driven approaches can also help operational decision-making in fire services~\cite{urfalieymen2025}.

Another important line of research examines the spatial structure of fire events. A case study from Central India showed that fire events were spatially clustered rather than randomly distributed, and that such information can support local firefighting resource planning~\cite{vadrevu2009}. Similarly, a study focusing on Galicia in northwestern Spain found that fire occurrence followed meaningful spatial patterns, highlighting the value of spatial analysis for fire prevention and firefighting planning~\cite{fuentessantos2013}. These studies are especially relevant to our work because they suggest that fire incidents are shaped by structured spatial patterns rather than random spatial distributions.

In the Turkish literature, however, many fire-related studies are mainly GIS-based and focus more on spatial planning or wildfire susceptibility than on urban municipal fire incident records. For example, the Antalya study used spatial and environmental variables to model fire-prone areas~\cite{abujayyab2022}. In addition, a study from Istanbul applied a GIS-based fuzzy multi-criteria approach to identify suitable locations for new fire stations, emphasizing the importance of population density, facilities that store dangerous materials, and proximity to main roads in urban fire planning~\cite{nyimbilierden2020}. Overall, previous studies have mainly examined response time, spatial patterns, or GIS-based fire risk separately. In contrast, our study brings these perspectives together by analyzing temporal patterns, operational behavior, and spatial variation within a single municipal fire dataset from Izmir.

\section{Dataset Description}

For this study, we use an official dataset obtained from the Izmir Metropolitan Municipality Fire Department records~\cite{izmirdata}. The dataset contains detailed intervention logs for fire incidents that occurred across the city of Izmir.

The observations cover the period from January 1, 2022, to August 31, 2025. The raw dataset includes 54,613 fire incident records and 23 variables describing temporal, spatial, operational, and impact-related aspects of each event. The recorded attributes include the incident date, fire type, cause of ignition, fire outcome, structure type, district, and address area. In addition, the dataset provides operational information such as dispatch time, arrival time in minutes, and the amount of extinguishing resources used, including foam, water, and chemical powder.

The dataset also includes impact-related variables that make it possible to examine the human and animal consequences of fire incidents. These variables record fatalities and injuries for male civilians, female civilians, and firefighters, as well as animal losses in different categories. As a result, the dataset supports the joint analysis of both operational performance and incident outcomes.

Overall, the dataset offers a rich basis for investigating urban fire dynamics in Izmir. Its coverage across different districts, fire types, and address areas makes it suitable for temporal, operational, and spatial analysis. At the same time, the presence of both frequent low-impact incidents and relatively rare severe cases allows the study to examine routine intervention patterns together with high-impact events. Descriptive information about the raw dataset, together with summary statistics and outlier analysis, is presented in Table~\ref{tab:dataset_summary_outliers}.

\begin{table}[t]
\centering
\caption{Comprehensive Dataset Summary with IQR Outlier Analysis.}
\label{tab:dataset_summary_outliers}
\scriptsize
\setlength{\tabcolsep}{3pt}
\renewcommand{\arraystretch}{1.2}
\begin{adjustbox}{width=\textwidth}
\begin{tabular}{l c c c c c c c c c}
\toprule
\textbf{Attribute} & \textbf{Type} & \textbf{Non-Null} & \textbf{Number of Missing Values} & \textbf{Min} & \textbf{Avg} & \textbf{Max} & \textbf{Mode} & \textbf{Bounds (IQR)} & \textbf{Outliers} \\
\midrule
Date & Temporal & 54,613 & 0 & 2022-01-01 & -- & 2025-08-31 & 2024-08-16 & -- & -- \\
Fire Type & Categorical & 54,613 & 0 & -- & -- & -- & GRASS & -- & -- \\
Cause of Ignition & Categorical & 54,613 & 0 & -- & -- & -- & CIGARETTE/MATCH & -- & -- \\
Fire Outcome & Categorical & 54,613 & 0 & -- & -- & -- & EXTINGUISHED AT BEGINNING & -- & -- \\
Structure Type & Categorical & 12,001 & 42,612 & -- & -- & -- & REINFORCED CONCRETE & -- & -- \\
Number of Male Fatalities & Numerical & 54,613 & 0 & 0 & 0.00 & 2 & 0 & [0.0, 0.0] & 69 \\
Number of Female Fatalities & Numerical & 54,613 & 0 & 0 & 0.00 & 5 & 0 & [0.0, 0.0] & 20 \\
Number of Firefighter Fatalities & Numerical & 54,613 & 0 & 0 & 0.00 & 1 & 0 & [0.0, 0.0] & 1 \\
Number of Male Injuries & Numerical & 54,613 & 0 & 0 & 0.01 & 10 & 0 & [0.0, 0.0] & 408 \\
Number of Female Injuries & Numerical & 54,613 & 0 & 0 & 0.01 & 9 & 0 & [0.0, 0.0] & 230 \\
Number of Firefighter Injuries & Numerical & 54,613 & 0 & 0 & 0.00 & 11 & 0 & [0.0, 0.0] & 45 \\
Number of Large Animal Deaths & Numerical & 54,613 & 0 & 0 & 0.00 & 69 & 0 & [0.0, 0.0] & 16 \\
Number of Small Animal Deaths & Numerical & 54,613 & 0 & 0 & 0.01 & 80 & 0 & [0.0, 0.0] & 38 \\
Number of Poultry Deaths & Numerical & 54,613 & 0 & 0 & 0.00 & 17,500 & 0 & [0.0, 0.0] & 80 \\
Number of Other Animal Deaths & Numerical & 54,579 & 34 & 0 & 40.01 & 1,242,000 & 0 & [0.0, 0.0] & 48 \\
Dispatch Time & Categorical & 54,613 & 0 & -- & -- & -- & 15:28 & -- & -- \\
Arrival Time (min) & Numerical & 54,591 & 22 & 0 & 5.97 & 1445 & 5 & [-3.0, 13.0] & 3,101 \\
Foam Used (kg) & Numerical & 54,613 & 0 & 0 & 3.91 & 15000 & 0 & [0.0, 0.0] & 1,291 \\
Water Used (m$^3$) & Numerical & 54,607 & 6 & 0 & 7.97 & 40000 & 1 & [-3.0, 5.8] & 5,380 \\
Chemical Powder Used (kg) & Numerical & 54,612 & 1 & 0 & 0.25 & 250 & 0 & [0.0, 0.0] & 1,461 \\
District & Categorical & 54,613 & 0 & -- & -- & -- & BORNOVA & -- & -- \\
Address Area & Categorical & 54,613 & 0 & -- & -- & -- & CITY CENTER & -- & -- \\
\bottomrule
\end{tabular}
\end{adjustbox}
\end{table}

\section{Exploratory Data Analysis}

As an initial step, the dataset is analyzed from multiple perspectives to extract meaningful insights.
\begin{figure}[t]
    \centering
    \includegraphics[width=0.6\linewidth]{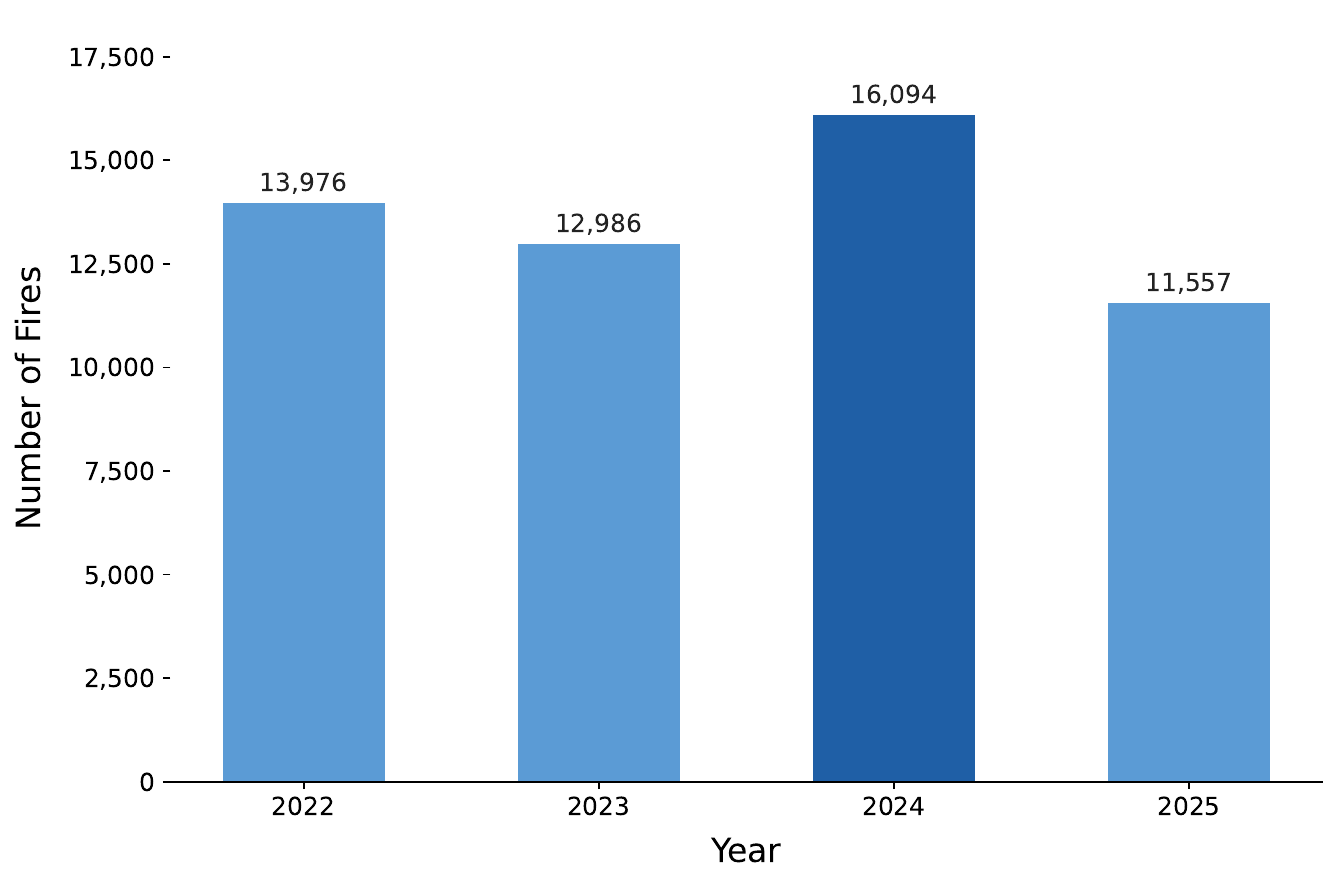}
    \caption{Annual distribution of recorded fire incidents between 2022 and 2025.}
    \label{fig:fires_per_year}
\end{figure}

As shown in Fig.~\ref{fig:fires_per_year}, the annual distribution shows a clear increase in 2024, with the number of fire incidents exceeding the values observed in previous years. According to official statistics published by the General Directorate of Forestry~\cite{ogm2024}, wildfire activity also increased across T\"urkiye during the same period. This suggests that the rise observed in Izmir may reflect a broader regional trend rather than only a local change. The lower value recorded for 2025 should not be interpreted as an actual decrease, since the dataset covers only the period up to the end of August and does not represent the full year~\cite{izmirdata}.

\begin{figure}[t]
    \centering
    \includegraphics[width=0.65\linewidth]{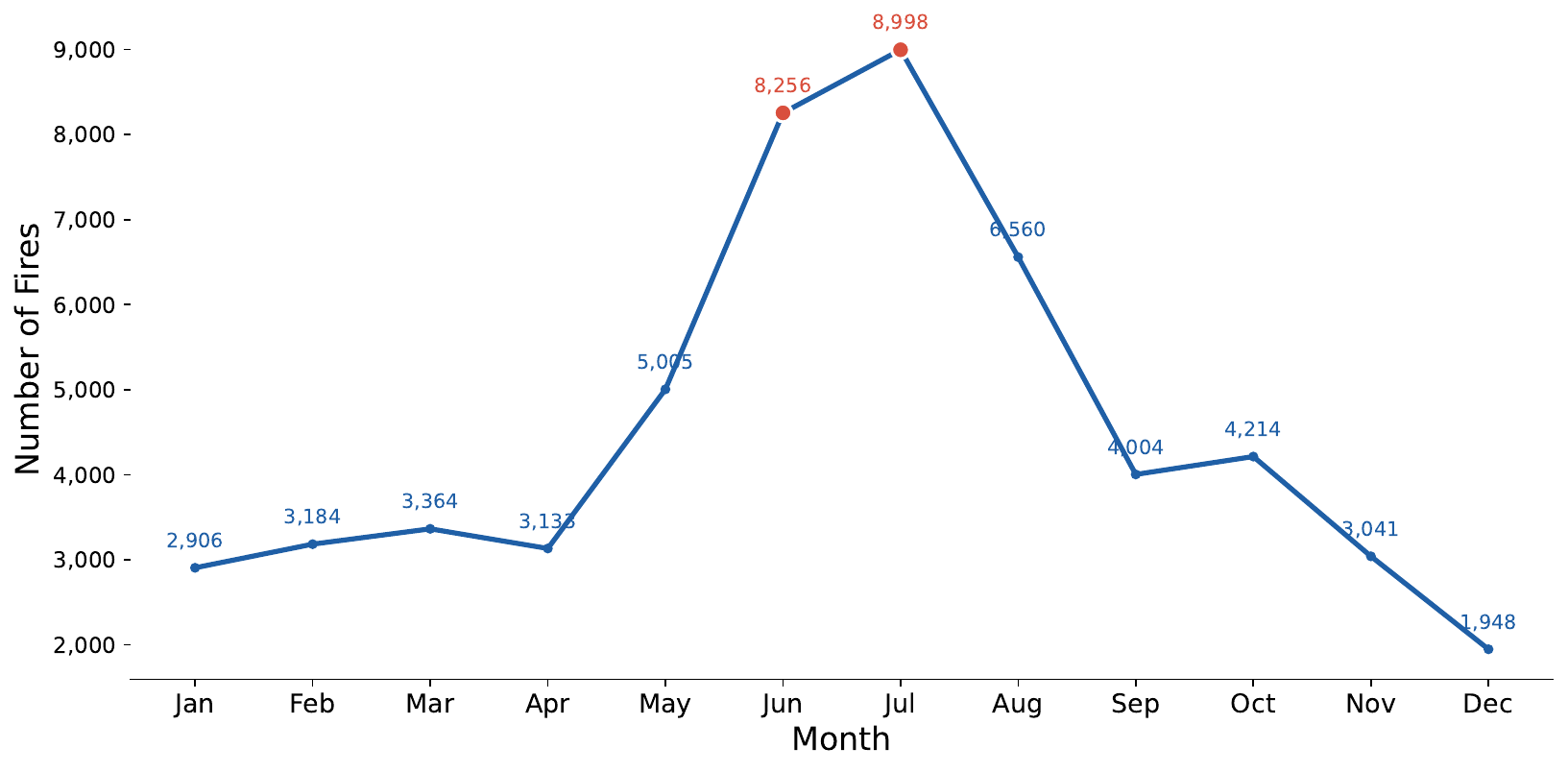}
    \caption{Total monthly fire incident counts aggregated across the 2022--2025 period.}
    \label{fig:seasonal_profile}
\end{figure}

When we examine the dataset, it can be seen that the number of fires in Izmir starts to increase in spring and reaches its highest level in summer, as illustrated in Fig.~\ref{fig:seasonal_profile}. June and July have the highest total numbers, with 8,256 and 8,998 incidents, respectively. After August, the number of fires begins to decrease toward the winter months. This pattern is also consistent with broader Mediterranean fire regimes, where summer fires are associated with hot, dry, and windy conditions~\cite{ghasemiazma2026}. These results suggest that fire prevention efforts should focus more on the period before summer, including early preparation of resources, vegetation control, and early warning systems.

\begin{figure}[t]
    \centering
    \includegraphics[width=0.75\linewidth]{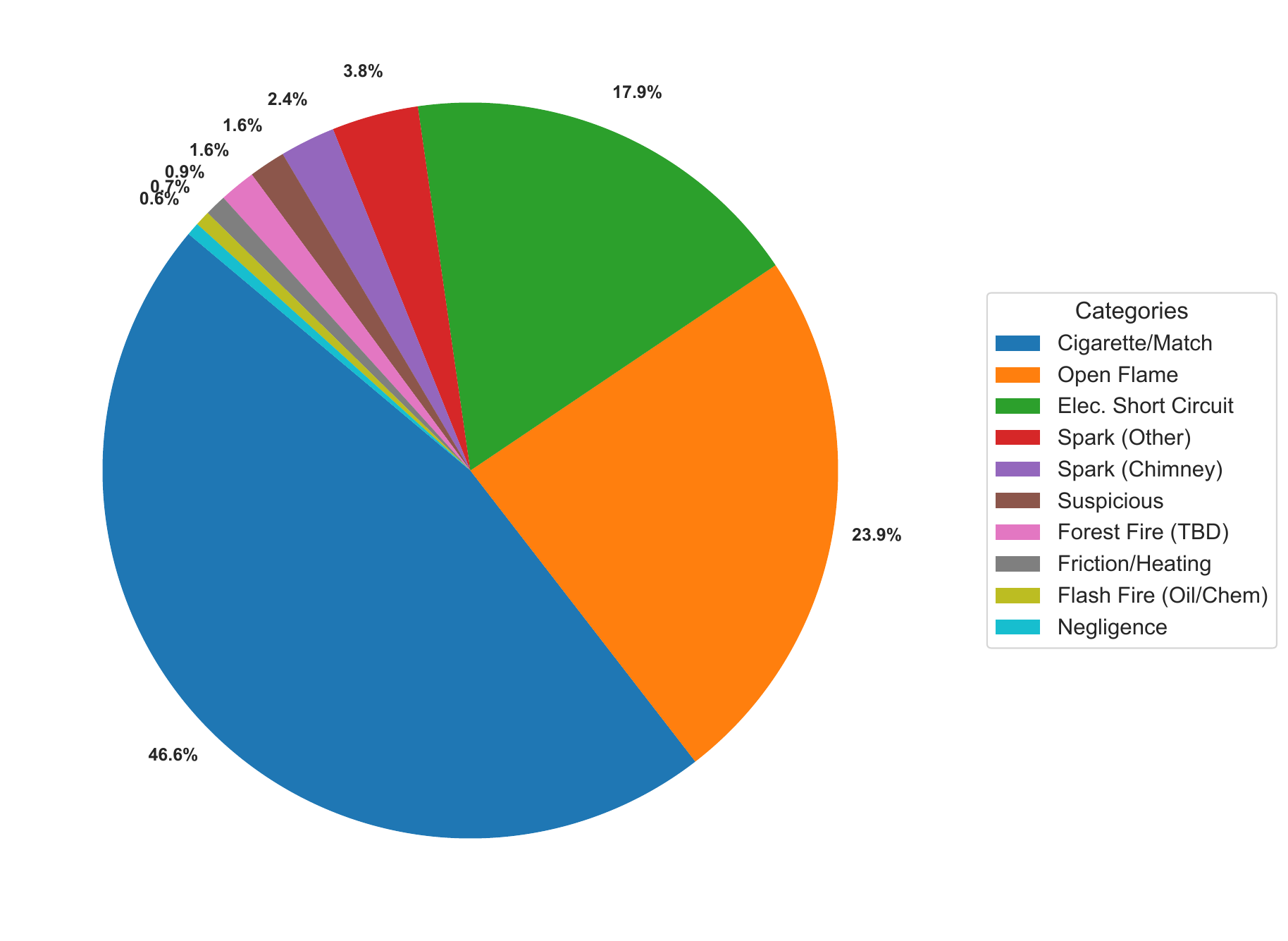}
    \caption{Distribution of the most common fire ignition causes in the Izmir dataset.}
    \label{fig:fire_causes}
\end{figure}

The pie chart in Fig~\ref{fig:fire_causes}. shows that fire incidents in Izmir are not evenly distributed across all causes. Most fires are concentrated in a few common causes. In particular, Cigarette/Match has the highest share, followed by Open Flame and Electrical Short Circuit. This shows that many fire incidents are related to common daily-life situations rather than rare causes. Based on this finding, prevention efforts should focus more on everyday fire risks. Public awareness, safer daily practices, and regular safety checks may help reduce the number of incidents in the city.

\begin{figure}[t]
    \centering
    \includegraphics[width=0.7\linewidth]{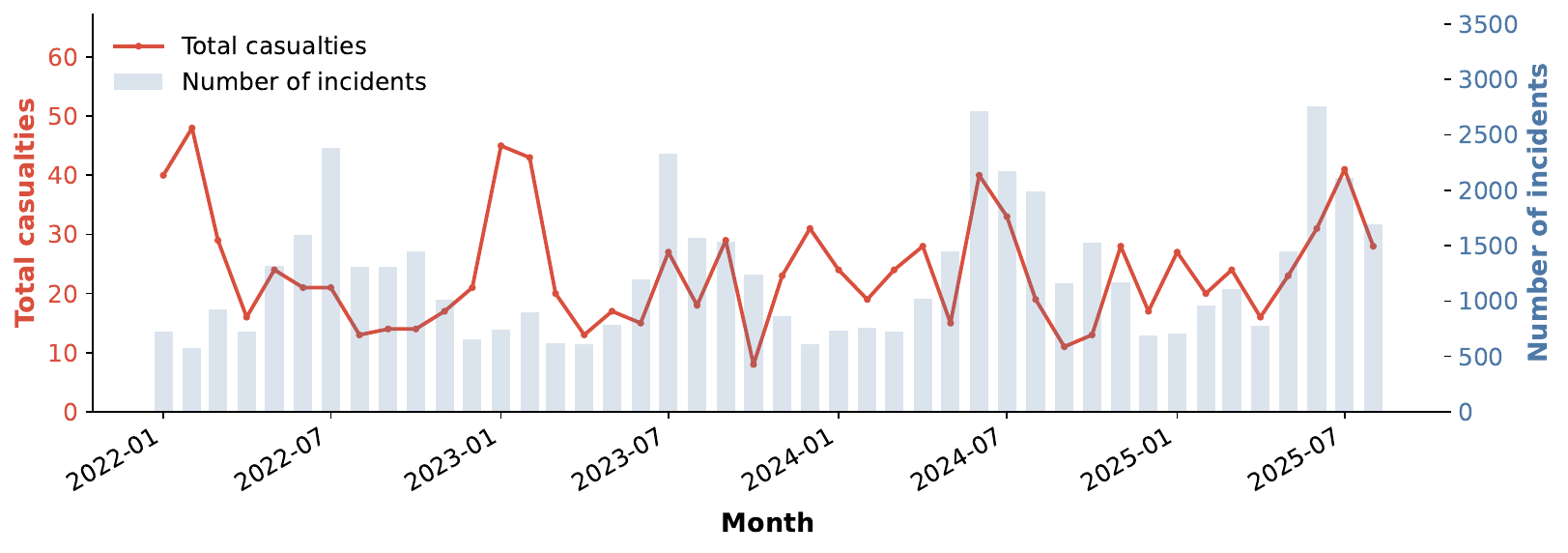}
    \caption{Monthly totals of casualties (fatalities + injuries) and corresponding number of fire incidents in Izmir.}
    \label{fig:monthly_casualties}
\end{figure}
When the monthly number of incidents is evaluated together with total casualty values over time, as presented in Fig.~\ref{fig:monthly_casualties}, it can be observed that months with higher incident counts do not necessarily correspond to the highest casualty levels. Although the number of fire incidents increases in certain periods, especially during the summer months, casualty values show a more irregular pattern and remain relatively low in many months. This suggests that casualty outcomes are not determined by incident frequency alone. Instead, they may also be influenced by other factors such as fire type, incident location, building conditions, and intervention circumstances. Therefore, the relationship between incident frequency and casualty outcomes appears to be more complex than a simple direct increase.

\begin{figure}[t]
    \centering
    \includegraphics[width=0.7\linewidth]{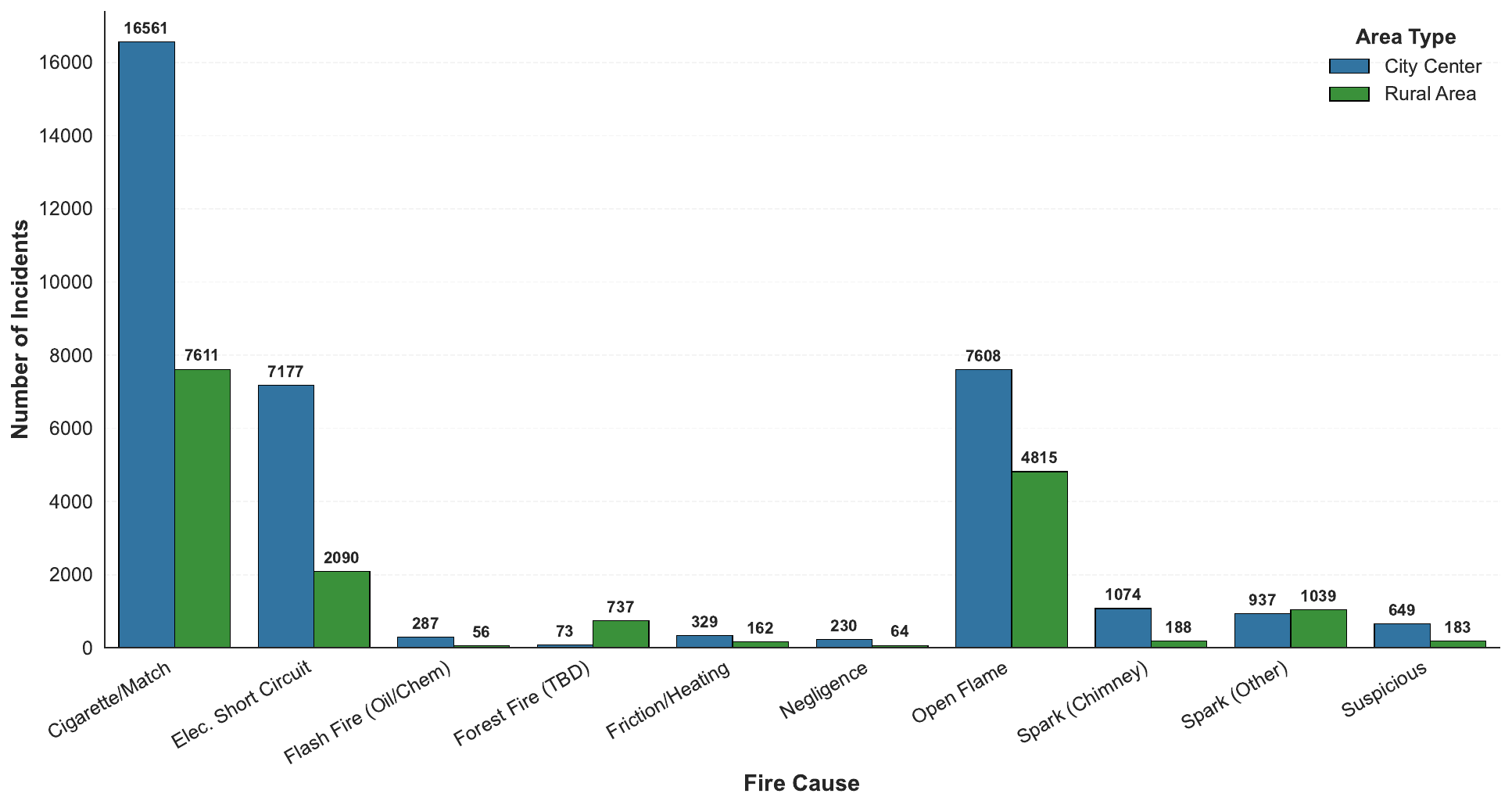}
    \caption{Distribution of major fire causes across city center and rural areas in Izmir.}
    \label{fig:fire_causes_area}
\end{figure}

To observe the differences between urban and rural patterns, Fig.~\ref{fig:fire_causes_area} compares the distribution of major fire causes across the city center and rural areas. The chart shows clear differences between these two area types. Cigarette/Match is the dominant cause in the city center, while Open Flame and Suspicious causes are relatively more visible in rural areas. Electrical Short Circuit is also common in both areas, especially in the city center. These results suggest that fire patterns change depending on the area type, and that prevention strategies may need to be adjusted accordingly.
\begin{figure}[t]
    \centering
    \includegraphics[width=0.80\linewidth]{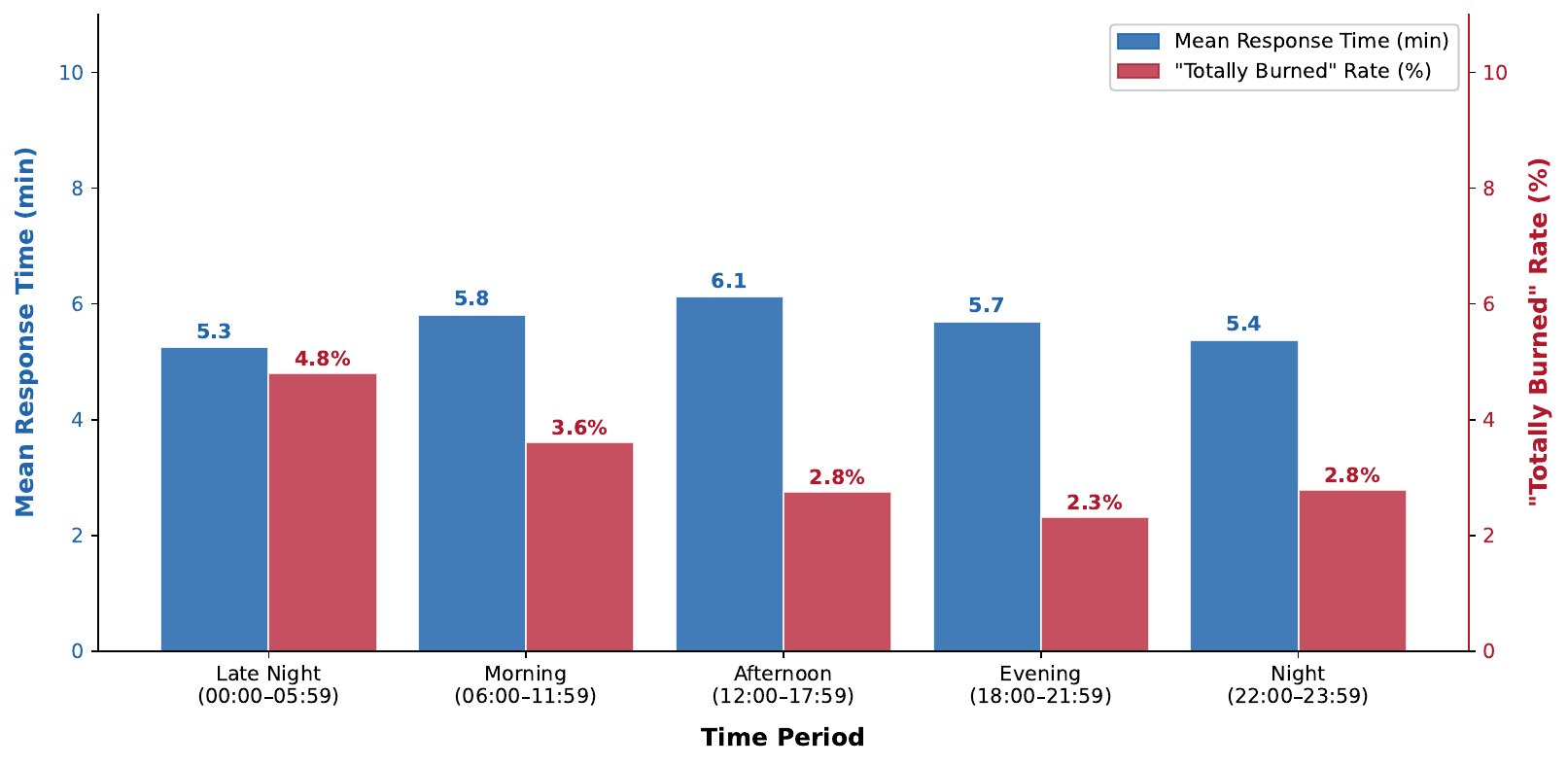}
    \caption{Mean response time and ``Totally Burned'' rate by time period in Izmir.}
    \label{fig:time_period_analysis}
\end{figure}
Fig.~\ref{fig:time_period_analysis} reveals a notable pattern across different time periods of the day. During the late-night hours (00:00--05:59), the mean response time remains relatively low, whereas the ``Totally Burned'' rate reaches its highest level. A possible explanation is that emergency teams may travel more quickly during nighttime hours due to reduced traffic congestion. However, fires occurring during this period may be detected later, as occupant activity and awareness are generally lower. Consequently, even when response times are relatively short, the fire may already have reached a more advanced stage by the time intervention begins. This suggests that fire severity may depend not only on response time but also on the timing of detection. In this respect, wider use of alarm systems, smoke detectors, and similar early warning mechanisms may help reduce the number of incidents resulting in severe damage.

\begin{figure}[t]
    \centering
    \includegraphics[width=0.8\linewidth]{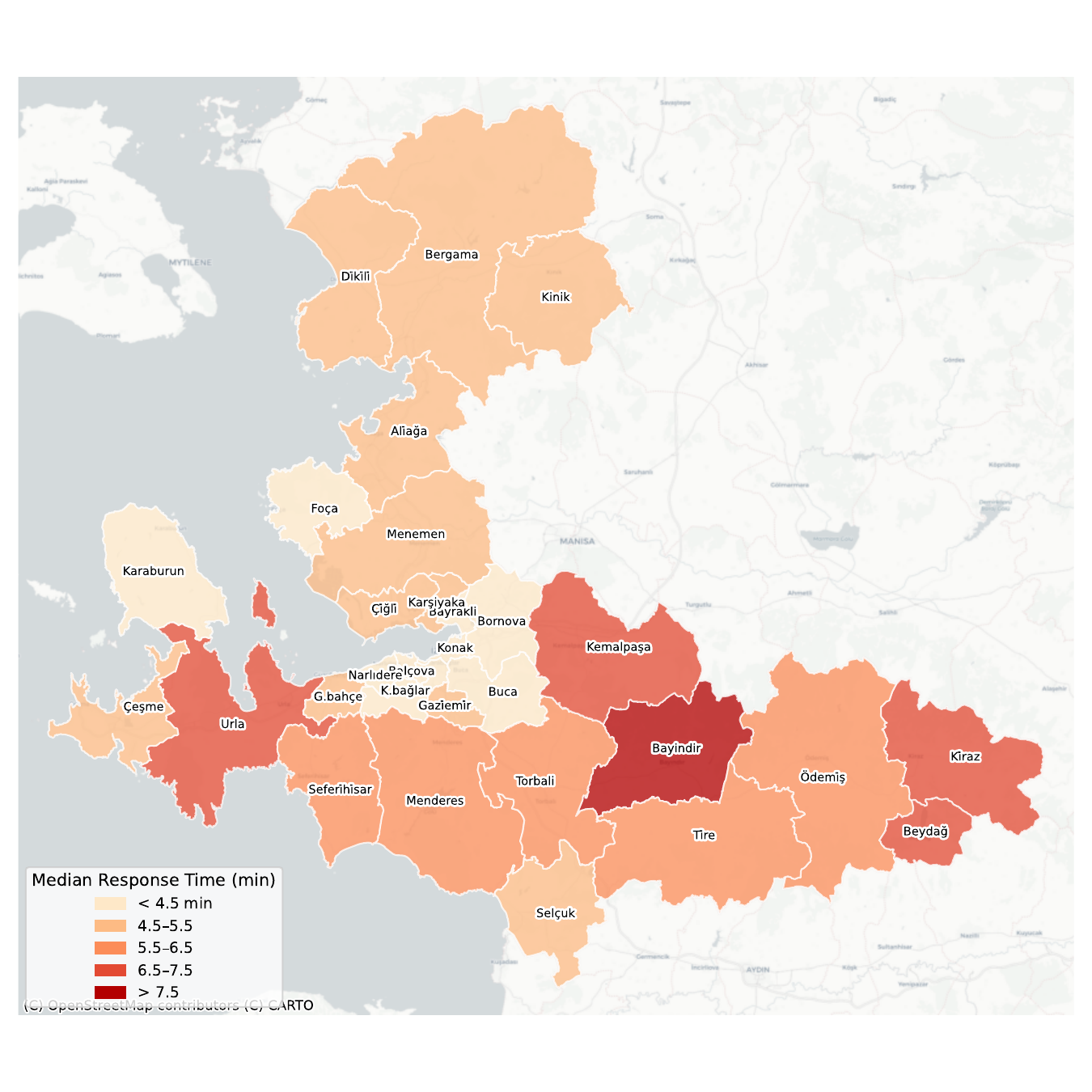}
    \caption{Median firefighter response time by district in Izmir.}
    \label{fig:median_response}
\end{figure}

Fig.~\ref{fig:median_response} highlights differences in median response times across districts in Izmir. Central districts such as Konak, Kar\c{s}{\i}yaka, Bornova, and Bayrakl{\i} tend to have lower median response times, whereas districts such as Bay{\i}nd{\i}r, \"Odemi\c{s}, Kiraz, and parts of Menderes show relatively higher values. This contrast suggests that response performance is not distributed evenly across the city. A possible explanation is that these differences are related not only to distance from the metropolitan center, but also to road accessibility, road network structure, travel distance, and station coverage. In this sense, districts with more limited access, longer travel routes, or fewer nearby stations may experience slower emergency response. From an operational perspective, these findings may help improve emergency planning and response capacity in districts with longer response times.

\begin{figure}[t]
    \centering
    \includegraphics[width=0.8\linewidth]{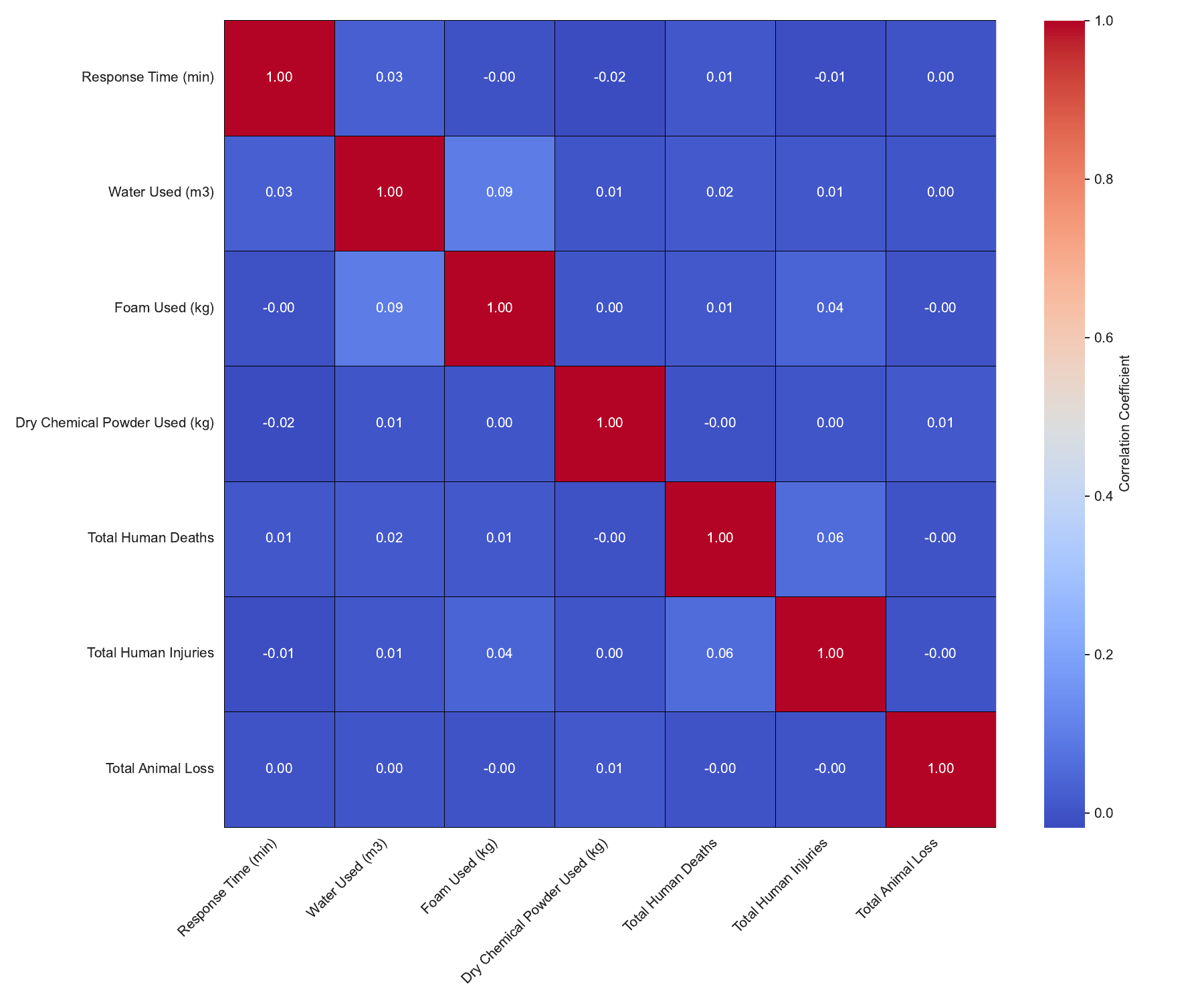}
    \caption{Correlation heatmap of key operational and impact indicators.}
    \label{fig:correlation_matrix}
\end{figure}

To investigate possible linear relationships between operational effort and incident impact, we performed a Pearson correlation analysis.  Fig.~\ref{fig:correlation_matrix} shows the resulting heatmap. In this analysis, some variables were combined into larger groups. Total human deaths and total human injuries were calculated by combining the related female, male, and firefighter categories, while total animal loss was obtained by summing the animal-related loss variables in the dataset. The correlation values are all very close to zero, and all absolute values stay below about 0.10. This means that the linear relationships between the variables are very weak. Response time has almost no linear correlation with casualty variables or resource usage. The strongest visible relationship is a small positive correlation between water and foam usage, which may show that these resources are often used together. In general, these results suggest that fire dynamics are more complex and cannot be explained well by simple pairwise relationships alone.
\section{Predicting Arrival Time}

After exploring the patterns in the dataset, we examined whether firefighter arrival time could be predicted using the available operational and contextual variables. Categorical variables were converted using one-hot encoding, and the dataset was divided into 80\% training and 20\% test sets. Extreme response-time values were filtered using an IQR-based approach, which retained approximately 94.3\% of the observations.

To estimate arrival time, we trained and compared several regression models. Linear Regression~\cite{weisberg2005applied} was used as a baseline approach, while Random Forest~\cite{breiman2001random} and Gradient Boosting~\cite{friedman2002stochastic} were applied as ensemble methods to capture potential nonlinear relationships in the data.

\begin{table}[t]
\centering
\caption{Performance of regression models on the test set.}
\label{tab:regression_performance}
\small
\setlength{\tabcolsep}{6pt}
\renewcommand{\arraystretch}{1.15}
\begin{tabular}{lcccc}
\toprule
\textbf{Model} & \textbf{RMSE (min)} & \textbf{MAE (min)} & \textbf{MAPE (\%)} & \textbf{$R^2$} \\
\midrule
Linear Regression & 2.023 & 1.508 & 37.49 & 0.327 \\
Ridge Regression  & 2.023 & 1.508 & 37.49 & 0.327 \\
Decision Tree     & 2.035 & 1.506 & 37.36 & 0.319 \\
Random Forest     & 1.985 & 1.467 & 36.33 & 0.352 \\
\textbf{Gradient Boosting} & \textbf{1.969} & \textbf{1.456} & \textbf{36.01} & \textbf{0.363} \\
\bottomrule
\end{tabular}
\end{table}

The results in Table~\ref{tab:regression_performance} show that the Gradient Boosting model achieved the best overall performance, producing the lowest RMSE and MAE values among the tested models.

\begin{figure}[t]
    \centering
    \includegraphics[width=0.55\linewidth]{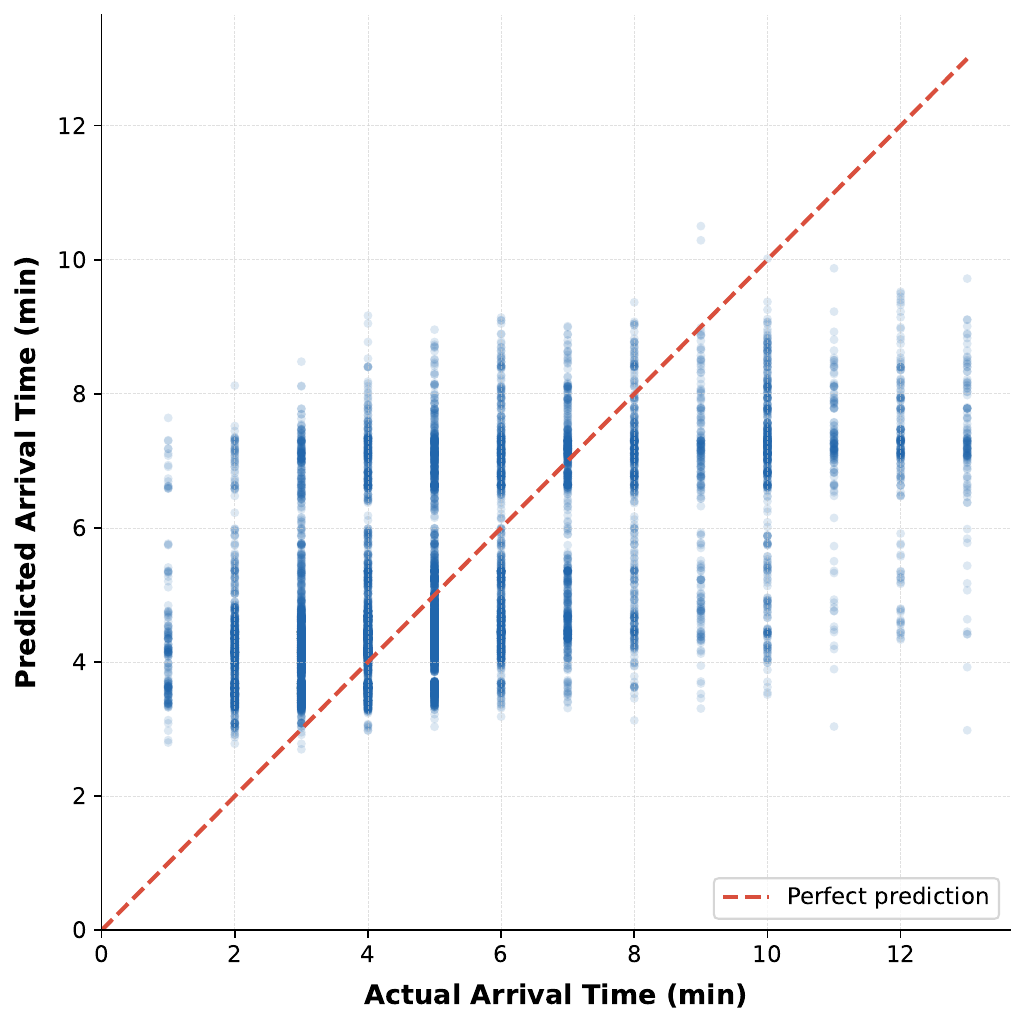}
    \caption{Comparison of actual and predicted response times (min) for the Gradient Boosting model.}
    \label{fig:actual_vs_predicted_gb}
\end{figure}
A closer examination of the prediction results helps us understand how the model behaves across different response-time values. As shown in Fig.~\ref{fig:actual_vs_predicted_gb}, predictions between approximately 4 and 8 minutes are generally closer to the perfect prediction line, which suggests that the model performs more consistently within this common response-time range. In contrast, prediction errors become more noticeable at the extremes of the distribution. Very short response times (below 4 minutes) are often overestimated, while response times above 10 minutes tend to be underestimated.

This pattern suggests that the current set of variables is not sufficient to fully explain extreme response-time cases. In particular, the dataset does not include some important spatial and operational information, such as which fire station responded to the incident, the travel distance to the fire location, and road accessibility conditions. These factors may directly affect arrival time and may help explain why the model has more difficulty in predicting extreme values. In future work, including such information in the dataset may improve prediction accuracy and provide a more detailed understanding of emergency response performance.

\section{Clustering Districts by Incident and Operational Characteristics}
District-level clustering was performed using the K-means algorithm, a par\-ti\-tion\-ing-based clustering method \cite{hartigan1979algorithm}. The optimal number of clusters was determined using both the elbow and silhouette methods \cite{rousseeuw1987silhouettes}, which consistently indicated $k = 3$ as the most suitable choice in terms of separation and interpretability. The identified clusters represent distinct district-level operational and risk profiles rather than individual incident types. These profiles differ in terms of incident frequency, response delay, resource intensity, severity indicators, and rural exposure. Based on these characteristics, the districts were grouped into three profiles: \textit{Urban High-Incident}, \textit{Operational Stress}, and \textit{Rural Exposure}.

\begin{figure}[h]
    \centering
    \includegraphics[width=0.85\linewidth]{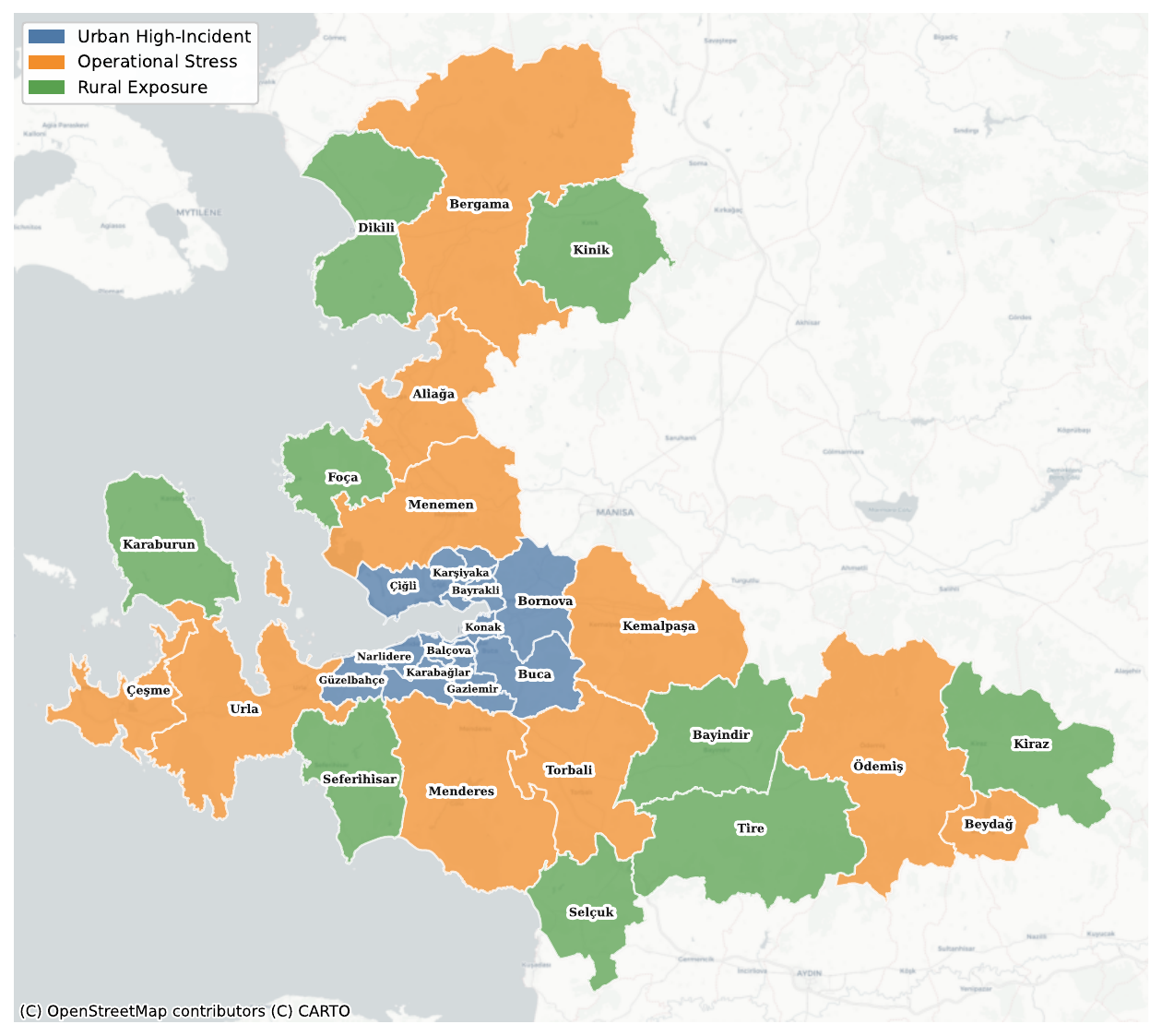}
    \caption{Spatial distribution of district clusters across Izmir.}
    \label{fig:district_clustering}
\end{figure}

Figure~\ref{fig:district_clustering} shows how these profiles are distributed across the districts of Izmir. The \textit{Urban High-Incident} cluster includes central districts such as Konak, Karşıyaka, Bornova, and Buca, where incident frequency is high and urban density is significant. The \textit{Operational Stress} cluster surrounds the metropolitan core and represents districts with noticeable operational load. In contrast, the \textit{Rural Exposure} cluster mainly covers peripheral districts, reflecting different risk and accessibility conditions. Overall, the cluster map suggests that fire dynamics in Izmir follow a structured spatial pattern rather than a random distribution.

\begin{figure}[H]
\centering
\begin{subfigure}[t]{0.32\textwidth}
\centering
\includegraphics[width=\linewidth]{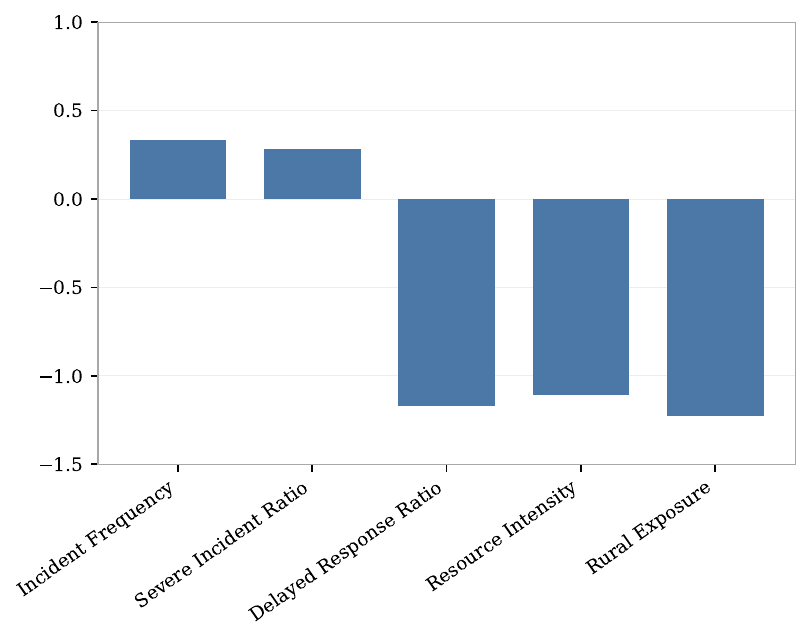}
\caption{Urban High-Incident}
\end{subfigure}
\hfill
\begin{subfigure}[t]{0.32\textwidth}
\centering
\includegraphics[width=\linewidth]{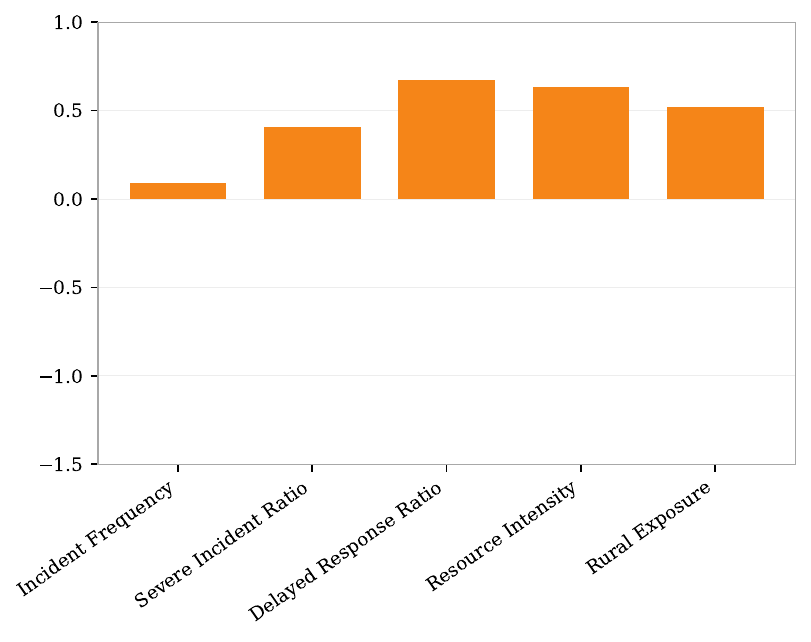}
\caption{Operational Stress}
\end{subfigure}
\hfill
\begin{subfigure}[t]{0.32\textwidth}
\centering
\includegraphics[width=\linewidth]{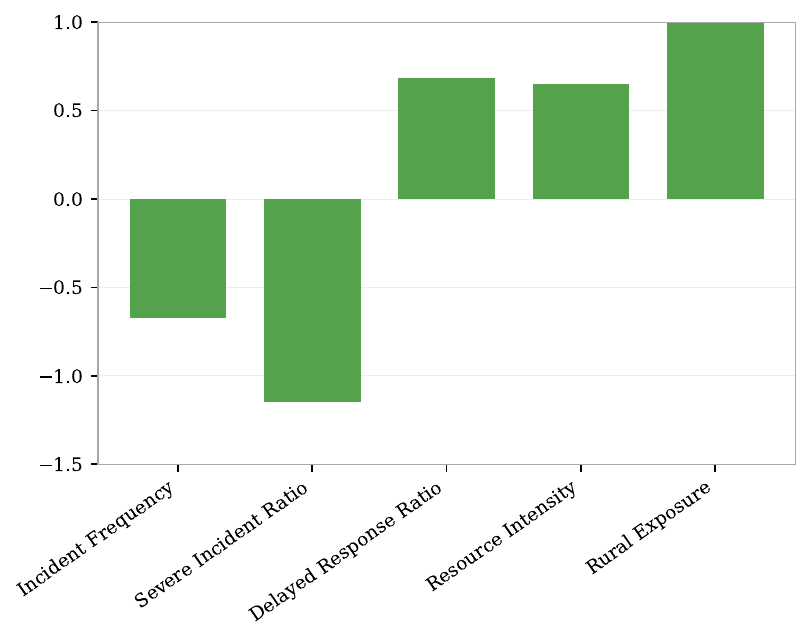}
\caption{Rural Exposure}
\end{subfigure}
\caption{Cluster centroid profiles obtained using the K-means algorithm.}
\label{fig:cluster_centroids}
\end{figure}

While the spatial map shows where these clusters are located geographically, their internal characteristics can be examined through the centroid profiles shown in Fig.~\ref{fig:cluster_centroids}. The clustering was based on five district-level features: incident frequency, severe incident ratio, delayed response ratio, resource intensity, and rural exposure. All variables were standardized using z-score normalization prior to clustering. Therefore, centroid values are expressed in standardized form, where positive values indicate above-average and negative values indicate below-average cluster characteristics relative to the district mean. The centroid profiles provide additional insight into how the clusters differ in terms of operational load, incident severity, and structural exposure factors.

\section{Conclusion}

In this study, we analyzed multi-year fire intervention records from the Izmir Fire Department to investigate structural patterns in urban fire dynamics. Using exploratory analysis, predictive modeling, and clustering techniques, we examined how operational and contextual variables relate to fire incidents and response performance. The results reveal clear seasonal and spatial variation in fire occurrences, while weak linear correlations indicate that fire outcomes are shaped by multiple interacting factors rather than a single dominant variable.

Clustering analysis identified three district-level operational profiles representing urban high-incident areas, operational stress zones, and districts characterized by rural exposure. Mapping these clusters across the city revealed distinct spatial patterns, with central metropolitan districts concentrating higher operational demand compared to peripheral areas. Such insights are valuable for understanding urban fire dynamics and can inform policy development, resource allocation, and strategic planning for municipal fire and emergency management.

\bibliographystyle{splncs04}
\bibliography{references}

\end{document}